\PassOptionsToPackage{hyperfootnotes=false}{hyperref}
\documentclass[fleqn,usenatbib]{mnras}
\usepackage{mathptmx}

\usepackage[T1]{fontenc}
\usepackage{graphicx,amsmath,amssymb,booktabs,etoolbox}
\makeatletter
\patchcmd{\@combinedblfloats}{\box\@outputbox}{\unvbox\@outputbox}
  {\typeout{3I MIRI: legacy two-column hyperlink fix applied.}}
  {\typeout{3I MIRI: legacy two-column hyperlink fix not needed.}}
\def\caption{\H@refstepcounter\@captype\@dblarg{\@caption\@captype}}
\def\@printed{Accepted manuscript\qquad\href{https://doi.org/10.1093/mnras/stag2142}{doi:10.1093/mnras/stag2142}}
\makeatother
\newcommand{\ti}{3I/ATLAS}

\title[\textit{JWST}/MIRI 3I ATLAS Nucleus constraints]{\textit{JWST}/MIRI constraints on the nucleus of interstellar comet 3I/ATLAS and the interstellar object size distribution}
\author[B. T. Bolin \& M. Delbo]{Bryce T. Bolin$^{1}$\thanks{E-mail: bbolin@eurekasci.com} and Marco Delbo$^{2,3}$\\
$^{1}$Eureka Scientific, Oakland, CA 94602, USA\\
$^{2}$Universit\'e C\^ote d'Azur, CNRS Lagrange, Observatoire de la C\^ote d'Azur, F 06304, Nice, France\\
$^{3}$University of Leicester, School of Physics and Astronomy, Leicester, LE1 7RH, UK}
\date{Accepted 2026 November 04. Received 2026 November 04; in original form 2026 October 21}
\pubyear{2026}
\hypersetup{extension=pdf,pdftitle={JWST/MIRI constraints on the nucleus of interstellar comet 3I/ATLAS and the interstellar object size distribution},pdfauthor={Bryce T. Bolin and Marco Delbo}}
\begin{document}
\pdfbookmark[0]{Main Letter}{main-letter}
\label{main:firstpage}
\volume{553}
\pagerange{stag2142}
\maketitle
\begin{abstract}
We analyse \textit{James Webb Space Telescope} Mid-Infrared Instrument (MIRI) F1800W imaging of comet 3I/ATLAS obtained on 2025 December 22 at heliocentric and \textit{JWST}-centric distances of 2.38 and 1.80 au. We model the coma and fit an empirical point-spread function (PSF) to a candidate unresolved component using four extraction prescriptions. {Assuming beaming parameter $\eta=1$, the Near-Earth Asteroid Thermal Model gives $D\simeq2.2$ km; fitting radii of 0.8--1.2 arcsec give 2.14--2.24 km.} Varying $\eta=0.6$--2.2 gives 1.78--3.20 km. Combining the thermal diameter with the optical nucleus magnitude gives geometric albedo $p_V=0.053\pm0.020$ at $\eta=1$. Using approximate discovery rates and diameters of 0.2, 0.8 and 2.2 km for interstellar objects (ISOs) 1I, 2I and 3I, we estimate mean populations of 13, 0.04 and 0.019 above these respective thresholds within 3 au. An approximate joint Poisson fit gives cumulative size--frequency exponent $q=2.87^{+0.93}_{-1.02}$ (68 per cent credible interval). An illustrative uniform prior over $\eta=0.6$--2.2 gives $q=2.77^{+0.97}_{-1.05}$. These slopes are compatible with collisional-cascade and Jupiter-family comet distributions, but will need to be confirmed in future observations of ISOs.
\par
\end{abstract}

\section{Introduction}
The sizes and abundances of interstellar objects (ISOs) constrain the population of extrasolar planetesimals ejected into interstellar space. The discovery of \ti\ on 2025 July 1 extended the sample beyond 1I/`Oumuamua and 2I/Borisov \citep{Denneau2025,Bolin2025}. Keck and Gemini imaging traced the extended dust coma through 2026 February \citep{BolinComprehensive2026}. For active objects, separating nucleus emission from dust requires a coma model and point-spread function (PSF), both of which affect the inferred size \citep{Lamy1998,Lamy2011,Jewitt2020,HuiLi2018}. Observations of 2I resolved an asymmetric coma and jets and constrained its nucleus, although dust limited rotational measurements \citep{Jewitt2020,Bolin2020,BolinLisse2020}.

Initial \textit{HST} imaging of \ti\ gave $D<5.6$ km \citep{Jewitt2025}, while post-perihelion nucleus extraction gave $D=2.6\pm0.4$ km \citep{Hui2026}, both assuming geometric albedo $p_V=0.04$. Non-gravitational acceleration and outgassing provide mass and size constraints, including lower limits when the acceleration is bounded above \citep{Jewitt2020}; their interpretation depends on uncertainties in the acceleration and outgassing law \citep{Spada2026}. Thermal observations constrain emitting area with a weaker albedo dependence for dark surfaces. We compare four nucleus extractions from archival MIRI imaging and use the resulting diameter in the residence-time size--frequency distribution (SFD) estimator of \citet{Bolin2020}, applied to all three ISOs.

\section{Observations and coma subtraction}
\label{sec:obs}
\textit{JWST} programme 5094 observed \ti\ with MIRI/F1800W on 2025 December 22. Eight SUB128 exposures provided 19.048 s of integration. At the midpoint of the observing interval, 08:13:04 UTC, the heliocentric and \textit{JWST}-centric distances were $r_h=2.3773$ au and $\Delta=1.7981$ au, with solar phase angle $22.55^\circ$. We use the moving-target Level 3 mosaic, denoted $J$ before coma subtraction, retaining its grid and error array. Its scale is $0.110403$ arcsec pixel$^{-1}$, corresponding to 144 km pixel$^{-1}$ and 1304 km arcsec$^{-1}$ at the comet (Supplementary Section~\ref{sec:provenance}).

\begin{figure*}
\centering
\includegraphics[width=0.93\textwidth]{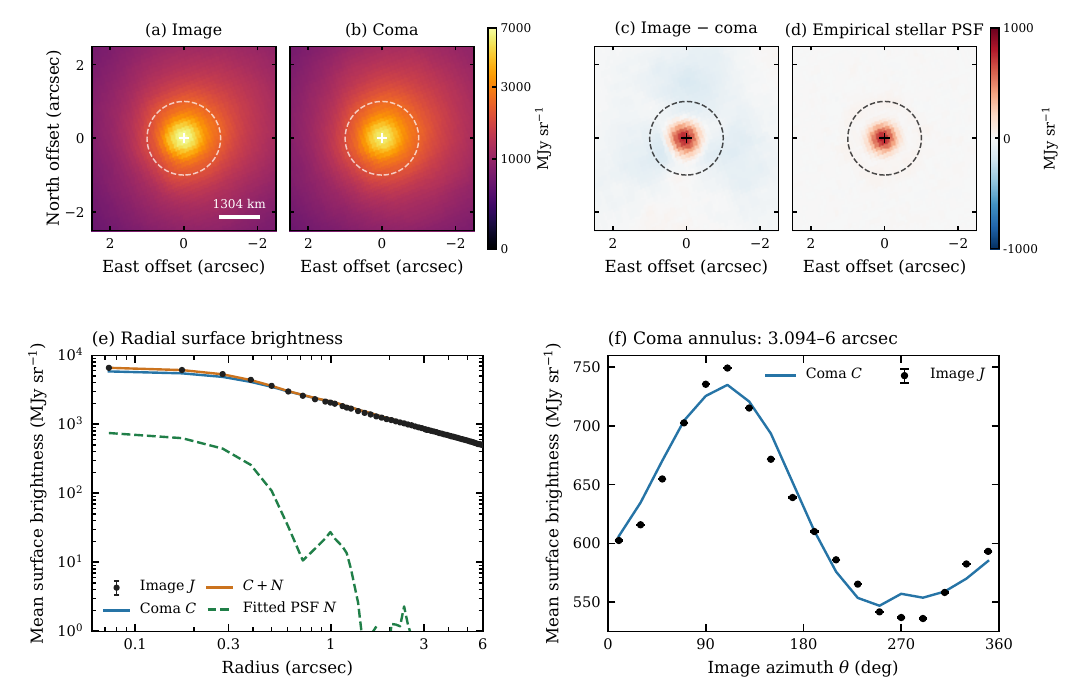}
\caption{MIRI/F1800W imaging of 3I/ATLAS on 2025 December 22: (a) observed image $J$, (b) convolved coma $C$, (c) $J-C$, and (d) empirical PSF at the fitted position, scaled to the Test~3 total flux of 10.176 mJy including the STPSF wing correction. Panels (a,b) share an asinh scale; (c,d) share a signed linear scale, in MJy sr$^{-1}$. North is up and east is to the left; circles mark a radius of 1 arcsec, crosses mark the coma centre, and the bar represents 1 arcsec (1304 km). (e) Radial means of $J$, $C$, fitted point-source image $N$ (green dashed) and $C+N$. Flux requires a two-dimensional integral, not the unweighted area under this logarithmic plot. (f) Mean brightness in $20^\circ$ sectors at 3.094--6 arcsec; azimuth runs from image $+x$ towards $+y$. Error bars propagate the mosaic error array, excluding pixel covariance and coma-model uncertainty; some are smaller than the symbols.}
\label{fig:images}
\end{figure*}

We construct the empirical PSF from MIRI/F1800W observations of GSPC P330-E, a G-type spectrophotometric standard and G2V solar analogue, obtained in programme 4498 on 2024 May 18. We subtract a background plane and apply a cosine taper between 2.5 and 3 arcsec to suppress wing noise and field contamination. The empirical full width at half maximum (FWHM) is 0.6188 arcsec. The Space Telescope point-spread-function simulation package (STPSF, formerly WebbPSF; \citealt{Perrin2014}) gives a retained-light fraction of 0.902689 for the taper, corresponding to a total-flux correction of $1/0.902689$. We use the empirical kernel for the fit and the synthetic calculation only for this correction (Fig.~\ref{fig:images}d).

We extrapolate the outer coma \citep{Lamy1998,HuiLi2018}, fitting the PSF-convolved model between $5\,\mathrm{FWHM}=3.094$ and 6 arcsec. Its intrinsic surface brightness is
\begin{equation}
 I_c(\rho,\theta)=A_4\left(\frac{\rho}{\rho_0}\right)^{-\gamma}M(\rho,\theta),\qquad \rho_0=4\,\mathrm{arcsec},
\label{eq:coma}
\end{equation}
with angular modulation
\begin{equation}
\begin{split}
 M(\rho,\theta)={}&1+g(\rho;t)(a_1\cos\theta+b_1\sin\theta)\\
 &+a_2\cos2\theta+b_2\sin2\theta,
\end{split}
\label{eq:angular}
\end{equation}
and radial first-harmonic modulation
\begin{equation}
 g(\rho;t)=\frac{\rho}{\rho_0}\frac{\rho_0^2+t^2}{\rho^2+t^2}.
\label{eq:turnover}
\end{equation}
Here $\rho$ and $\theta$ are angular radius and image-plane azimuth about the coma centre. {The radial fit gives $A_4=689.955\pm0.037$ MJy sr$^{-1}$ at $\rho_0$ and $\gamma=0.78857\pm0.00028$, assuming independent pipeline errors. We hold these values fixed when fitting the angular terms.} The coefficients $a_j,b_j$ describe angular harmonics, and $t=1.805$ arcsec is the fitted spatial turnover scale of the first harmonic. The function $g$ peaks at $\rho=t$ and satisfies $g(\rho_0;t)=1$; the semicolon separates the radial coordinate from the fitted parameter. We apply the modulation before convolution and fit the resulting coma model in the outer annulus. For the unit-sum empirical kernel $P$, the convolved coma is $C=P*I_c$, where $*$ denotes convolution, and the coma-subtracted image is $J-C$. {We fix the additional background to zero because no independent sky measurement is available; Supplementary Section~\ref{sec:background_sensitivity} tests its effect.} The fitted coefficients, numerical integration and photometric corrections are given in Supplementary Section~\ref{sec:coma_details}.

We compare a fixed PSF position (Control), a free PSF position (Test~1), a common coma/PSF centre (Test~2), and a radially varying first harmonic (Test~3). In Test~3, the point source lies 0.029 arcsec from the coma centre and the residuals improve, including at 1.2--3.094 arcsec outside the fitting masks. The outer-coma azimuthal modulation is qualitatively consistent with the approximately anti-sunward dust enhancement in the MIRI spectroscopic profiles of \citet[][their Fig.~7]{BelyakovMIRI2026}. Differences in wavelength, epoch and annulus prevent a direct comparison of contrast (Supplementary Section~\ref{sec:coma_details}). Their mineralogical analysis finds an amorphous-silicate-dominated coma \citep{BelyakovSilicates2026}.

\section{Compact emission and thermal size}
\label{sec:thermal}
We fit the empirical PSF within 1 arcsec using inverse-variance image weights, following nucleus/coma separation in \textit{Spitzer} and WISE/NEOWISE studies \citep{Fernandez2013,Bauer2015,Bauer2017,Schambeau2015}. We integrate the fitted point-source image $N$ and apply the STPSF retained-light correction once. The radial profile in Fig.~\ref{fig:images}(e) requires annular weighting $2\pi\rho\,d\rho$ for this integration. Test~3 gives $F_{\nu,\mathrm{PSF}}=10.176$ mJy, which we use for NEATM without a further aperture correction. {The fixed-coma formal error is 0.019 mJy; propagating the sequential coma fit increases it to 0.103 mJy for independent pipeline errors. The fitted point source contributes 3.46 per cent of the observed signal within 1 arcsec. Supplementary Sections~\ref{sec:radius_sensitivity}--\ref{sec:pixel_covariance} quantify the fitting-radius and pixel-covariance sensitivities.}

As an aperture double check, we mask negative pixels in $J-C$ within 1 arcsec and apply the identical mask to the PSF when computing the correction (Supplementary Section~\ref{sec:masked}). For Test~3, the 7.519-mJy aperture sum becomes 10.770 mJy after correction, 5.84 per cent above the fitted PSF flux. Differences across the four prescriptions are 4.71--9.93 per cent (Table~\ref{tab:methods}). The estimates share the same coma subtraction and are therefore correlated; selecting positive residuals also preferentially retains upward noise fluctuations.

\begin{table*}
\centering
\caption{PSF fluxes, matched-mask aperture double checks and NEATM diameters at $\eta=1$. The difference is $100(F_{+,\mathrm{corr}}/F_{\nu,\mathrm{PSF}}-1)$. {Tabulated errors hold the coma fixed and use diagonal pipeline errors; diameter errors additionally include an assumed thermal-normalisation allowance. Propagated coma errors and other sensitivities are reported separately.}}
\label{tab:methods}
\begin{tabular}{lrrrr}
\toprule
Prescription & $F_{\nu,\mathrm{PSF}}$ (mJy) & $F_{+,\mathrm{corr}}$ (mJy) & Difference (\%) & $D_{\mathrm{PSF}}$ (km)\\
\midrule
Control: fixed PSF position & $10.219\pm0.019$ & 11.234 & 9.93 & $2.204\pm0.026$\\
Test 1: free PSF position & $10.590\pm0.018$ & 11.089 & 4.71 & $2.243\pm0.027$\\
Test 2: common coma/PSF centre & $9.927\pm0.019$ & 10.479 & 5.55 & $2.172\pm0.026$\\
Test 3: radial first harmonic & $10.176\pm0.019$ & 10.770 & 5.84 & $2.199\pm0.026$\\
\bottomrule
\end{tabular}
\end{table*}

The Near-Earth Asteroid Thermal Model \citep[NEATM;][]{Harris1998} gives a spherical dayside temperature $T=T_{\rm SS}\mu_0^{1/4}$, where $\mu_0=\cos i$ and $i$ is the angle between the outward surface normal and the direction towards the Sun. Thus $\mu_0>0$ selects illuminated elements ($i<90^\circ$); night-side emission is zero. The subsolar temperature is
\begin{equation}
 T_{\rm SS}=\left[\frac{(1-A)S_\odot}{\eta\epsilon\sigma r_h^2}\right]^{1/4}.
\label{eq:temperature}
\end{equation}
Here $A$ is the Bond albedo, $S_\odot$ is the solar irradiance at 1 au, $\sigma$ is the Stefan--Boltzmann constant, $\epsilon$ is the emissivity and $r_h$ is in au. The beaming parameter $\eta$ represents thermal-inertia, roughness and viewing effects \citep{Delbo2015}. Integrating the temperature-dependent Planck radiance over the visible, illuminated surface gives the model flux \citep{DelboThermal2002}. Each element has area $dS=(D/2)^2d\Omega$, where $d\Omega$ is a solid-angle element on the unit sphere, so $F_\nu\propto D^2$ at fixed $\eta$ and geometry. The projected disc area is $\pi D^2/4$. A single band cannot determine both $\eta$ and emitting area.

We calculate NEATM fluxes with $\eta=1$, $p_V=0.05$, $\epsilon=0.9$ and optical slope parameter $G=0.15$, giving $A=p_V(0.290+0.684G)=0.01963$. A 1-km sphere at the observing geometry produces 2.10420 mJy at 17.875 $\mu$m. We therefore obtain $D=\sqrt{F_{\nu,\mathrm{PSF}}/(2.10420\,\mathrm{mJy})}\,\mathrm{km}$ (Table~\ref{tab:methods}). Supplementary Section~\ref{sec:thermal_details} describes the monochromatic conversion and uncertainty propagation.

\begin{figure}
\centering
\includegraphics[width=0.96\columnwidth]{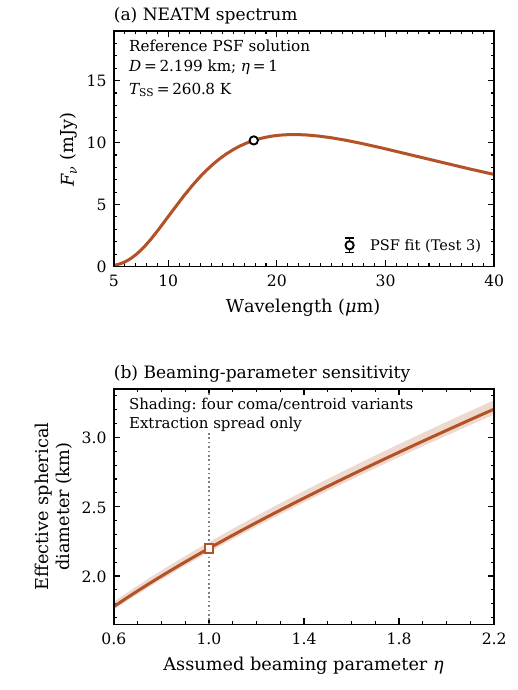}
\caption{Test~3 NEATM calculation. (a) Spectrum for $D=2.199$ km, $\eta=1$, $p_V=0.05$ and $\epsilon=0.9$; the point is 10.176 mJy at 17.875 $\mu$m, with a {fixed-coma formal error} smaller than the symbol. Grey shading marks the F1800W half-maximum response interval. (b) Diameter versus assumed $\eta$; the square marks $\eta=1$. Shading spans the four extractions and does not represent a confidence interval.}
\label{fig:thermal}
\end{figure}

The four diameters span 2.172--2.243 km. {Propagating the coma error and retaining the assumed thermal-normalisation term gives a 0.028-km diameter allowance at $\eta=1$. Combining this with the downward/upward extraction offsets of 0.027/0.044 km gives $2.20^{+0.05}_{-0.04}$ km after rounding. This allowance excludes pixel correlations, PSF mismatch and background uncertainty and is not a calibrated total confidence interval. Changing the fitting radius alone gives 2.14--2.24 km.} Varying the unconstrained beaming parameter over $\eta=0.6$--2.2 gives $D=1.78$--3.20 km (Fig.~\ref{fig:thermal}), also a sensitivity range rather than a confidence interval. The comet mean $\eta=1.03\pm0.11$ \citep{Fernandez2013} motivates values near unity but does not constrain $\eta$ for this ISO.

Combining the thermal diameter with $H_V=17.1\pm0.4$ \citep{Hui2026} gives $p_V=0.053\pm0.020$ at $\eta=1$, with the propagated uncertainty dominated by the optical magnitude. Both measurements depend on coma subtraction, and the albedo error excludes rotational variability and phase differences between the observing epochs. Our diameter satisfies the initial $D<5.6$-km limit \citep{Jewitt2025} and agrees with the optical estimate of $2.6\pm0.4$ km at $p_V=0.04$ \citep{Hui2026}. It also overlaps the $D=0.4$--3.6-km range derived at $p_V=0.08$ for P/2019 LD2, a transitioning Centaur and Jupiter-family comet (JFC) precursor \citep{Bolin2021}.

\section{Application to the ISO size distribution}
\label{sec:sfd}
For a two-body hyperbola \citep{Fitzpatrick2012}, define the positive semimajor-axis magnitude $A_h=\mu_\odot/v_\infty^2=|a_{\rm orb}|$ and eccentricity $e=1+r_p/A_h$, where $\mu_\odot=GM_\odot$, $v_\infty$, $a_{\rm orb}$ and $r_p$ are the solar gravitational parameter, asymptotic speed, orbital semimajor axis and perihelion distance. The radius at hyperbolic anomaly $H$ is $r=A_h(e\cosh H-1)$, giving the boundary anomaly and residence time within radius $R$:
\begin{equation}
\begin{aligned}
 H_R&=\operatorname{arcosh}\!\left(\frac{1+R/A_h}{e}\right),\\
 \tau(R)&=2\sqrt{\frac{A_h^3}{\mu_\odot}}(e\sinh H_R-H_R).
\end{aligned}
\label{eq:residence_main}
\end{equation}
The factor two includes inbound and outbound motion. Using $R=3$ au, $r_p=1.356$ au, $v_\infty=58$ km s$^{-1}$ and $\mu_\odot=1.3271244004\times10^{11}$ km$^3$ s$^{-2}$ in consistent units gives $A_h=0.2637$ au, $e=6.142$, $H_R=1.3256$ and $\tau_3=148.30$ d ($0.4060$ yr). Supplementary Section~\ref{sec:residence} compares this calculation with the perturbed JPL Horizons trajectory.

The mean number $N(>D)$ of ISOs larger than $D$ within 3 au is their stationary arrival rate $\Gamma(>D)$ multiplied by a representative mean residence time $\tau$. This expected population can be below one; it is distinct from the point-source image $N$ in Fig.~\ref{fig:images}. For $k$ discoveries during $T$, with a detected fraction $c$ of incoming objects, \citet{Bolin2020} estimate
\begin{equation}
 \widehat\Gamma=\frac{k}{cT},\qquad \widehat N=\widehat\Gamma\tau=\frac{k\tau}{cT},
\label{eq:occupancy}
\end{equation}
where hats denote estimates. For 3I, $k_3=c_3=1$ and $T_3=21$ yr give
\begin{equation}
 \widehat N_3=\frac{1\times0.4060\,\mathrm{yr}}{1\times21\,\mathrm{yr}}=0.0193.
\label{eq:occupancy3}
\end{equation}
Thus one inferred arrival per 21 yr, spending 0.406 yr inside 3 au, gives a mean occupancy of 0.0193. The fractional value describes the time-averaged population, not a fractional detection. We use 3I's orbit as representative; its residence time differs from the interval during which it could be detected. The 21-yr baseline extends the 15-yr CCD-era interval of \citet{Bolin2020} to 2025. Setting $c_3=1$ assumes complete coverage throughout this interval, although sky coverage, limiting magnitude and activity-dependent completeness vary \citep{Jedicke2016}. We assess sensitivity to $c_3T_3$ by varying $T_3$ and $c_3$ below.

We retain $\widehat N_1=13$ and $\widehat N_2=0.04$ from \citet{Bolin2020}. The 1I estimate applies gravitational focusing to the \citet{Meech2017} estimate of approximately one 1I-like object within 1 au, rather than scaling by the volume ratio $3^3$. The 2I estimate uses its residence time and a 15-yr search interval. Neither is recalculated for the 21-yr baseline. We assign diameter thresholds $D_1=0.2$, $D_2=0.8$ and $D_3=2.2$ km. The 1I size follows \citet{Bolin2018}, rescaled to $p_V=0.05$, and is allowed by its \textit{Spitzer} non-detection for high-$\eta$ models \citep{Trilling2018}. For 2I we use the nominal radius of 0.4 km (diameter 0.8 km) from \citet{Jewitt2020}, assuming unit active fraction of the Sun-facing hemisphere. This is consistent with the separate $D<1.4$-km limit from \citet{Bolin2020}. Supplementary Section~\ref{sec:historical} gives the input conversions.

\begin{figure}
\centering
\includegraphics[width=0.96\columnwidth]{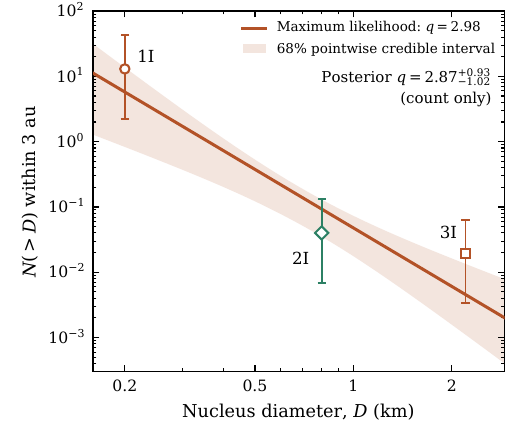}
\caption{Joint Poisson SFD inference. Points give mean populations within 3 au above 0.2, 0.8 and 2.2 km: 13, 0.04 and 0.0193. These are individual-discovery abundance estimates, not cumulative catalogue counts. Bars are 68.27 per cent one-discovery counting intervals at fixed $E_i$. The line is the maximum-likelihood power law; shading gives pointwise 68.27 per cent credible intervals for mean abundance, marginalising over both slope and normalisation. The annotation gives the marginal slope median and interval. Diameter and selection sensitivities are evaluated separately (Supplementary Section~\ref{sec:sensitivity}).}
\label{fig:sfd}
\end{figure}

We associate each abundance estimate with its adopted diameter threshold and fit all three simultaneously with a common cumulative power law,
\begin{equation}
 N(>D)=N_0\left(\frac{D}{1\,\mathrm{km}}\right)^{-q}.
\label{eq:sfd}
\end{equation}
Here $N_0$ is the mean number above 1 km and $-q$ is the logarithmic slope. Each abundance estimate derives from one discovery. We use a Poisson likelihood to retain the asymmetric counting uncertainty, assigning observed counts $k_i=1$. The expected discovery counts are
\begin{equation}
 \mu_i=E_iN_0\left(\frac{D_i}{1\,\mathrm{km}}\right)^{-q},\qquad E_i=\frac{1}{\widehat N_i}.
\label{eq:expected_counts}
\end{equation}
The fixed factor $E_i$ converts population to expected discoveries, with $\mu_i=1$ when $N(>D_i)=\widehat N_i$. The adopted values are $E_1=1/13$, $E_2=25$ and $E_3=c_3T_3/\tau_3=51.72$. For each trial $N_0$ and $q$, we calculate the probability of one discovery at each fixed $E_i$ and multiply the three Poisson terms. We marginalise over $N_0>0$ with log-uniform prior $p(N_0)\propto1/N_0$ and adopt a uniform prior on $q\geq0$. The resulting slope is $q=2.87^{+0.93}_{-1.02}$, with a central 68.27 per cent interval (Fig.~\ref{fig:sfd}); Supplementary Section~\ref{sec:joint_sfd} gives the derivation and numerical expression.

These inputs describe three individual-discovery abundance estimates, not cumulative catalogue counts of three, two and one. Their diameter thresholds overlap: an object larger than 2.2 km also exceeds 0.8 and 0.2 km. The product of one-discovery likelihoods is therefore an approximation for heterogeneous discovery selections. Its interval propagates Poisson counting uncertainty at fixed diameters and $E_i$, excluding survey-completeness uncertainty and correlations between the cumulative abundance estimates.

The four extraction diameters give slope medians of 2.84--2.89, compared with 2.35--3.16 over $\eta=0.6$--2.2. Marginalising over an illustrative uniform prior on $\eta$ gives $q=2.77^{+0.97}_{-1.05}$. The assumed beaming parameter therefore has a larger effect than the four tested extraction prescriptions. Using $T_3=15$ yr gives $q\simeq2.77$, while $c_3=0.1$ at $T_3=21$ yr gives $q\simeq2.35$. {Reducing the 2I diameter to 0.4 km gives $q=1.55^{+1.19}_{-0.83}$, demonstrating its effect on the inferred slope (Supplementary Section~\ref{sec:sensitivity}).}

\section{Discussion}

\citet{Bolin2020} derived cumulative logarithmic slope $-3.38\pm1.18$ ($q=3.38\pm1.18$ here) from 1I and 2I. Our three-object estimate, $q=2.87^{+0.93}_{-1.02}$, is shallower but consistent within uncertainties. Different diameters and fitting procedures prevent attributing this change solely to 3I.
\label{sec:discussion}
The differential law $dN/dD\propto D^{-(q+1)}$ gives $q+1=3.87^{+0.93}_{-1.02}$, including the self-similar, steady-state collisional-cascade value 3.5 within its 68 per cent interval ($q=2.5$; \citealt{Dohnanyi1969}). Destructive collisions replenish debris-disc dust \citep{Wyatt2008}, while ISOs may sample larger planetesimals and fragments ejected by planets. The slope alone does not distinguish collisional fragments from surviving primordial planetesimals. Tidal disruption and subsequent fragmentation near white dwarfs could also produce 0.1--1-km ISOs \citep{RafikovInterstellar2018}. Size-dependent critical specific disruption energy $Q_D^\star$ can change cascade slopes and generate SFD waves \citep{Wyatt2011,Bottke2005a,Bottke2023,KenyonCharon2020}. Differences in composition, porosity and internal structure may shift the strength--gravity transition across 0.2--1~\mbox{km} \citep{Benavidez2025}, changing the relative contributions from different extrasolar systems. The combined SFD need not be universal; our uncertainty precludes resolving waves or a unique disruption law.

For Solar System comets, \textit{Spitzer} gives cumulative $q\simeq1.9$ for JFCs \citep{Fernandez2013}, while debiased NEOWISE estimates give $2.3\pm0.2$ for JFCs and $1.0\pm0.1$ for long-period comets (LPCs; \citealt{Bauer2017}). The JFC and LPC slopes lie within our 68 and 95 per cent intervals, respectively. \citet{FernandezSize2012} infer a segmented LPC size distribution that flattens towards smaller nuclei, using total magnitudes calibrated against non-gravitational mass estimates. The activity and survey model of \citet{Boe2019} gives flattening below about 2.8 km; its small-nucleus magnitude slope, $\alpha=0.07\pm0.03\,\mathrm{(stat)}\pm0.09\,\mathrm{(sys)}$, corresponds to asymptotic cumulative $q=5\alpha=0.35$, shallower than our median.

The PRobe far-Infrared Mission for Astrophysics (PRIMA) could extend thermal-diameter measurements to additional ISOs \citep{BolinPRIMA2025}, with optical photometry providing albedos. Larger samples would improve SFD constraints, although active objects still require nucleus/coma separation.

\section{Conclusions}
{We recover a candidate unresolved component with NEATM diameter $\simeq2.2$ km and geometric albedo $0.053\pm0.020$ at $\eta=1$. Coma subtraction, pixel correlations and unconstrained beaming broaden the uncertainty beyond the formal fit errors.} Combining the three ISO abundance estimates gives $q=2.87^{+0.93}_{-1.02}$, consistent with collisional-cascade and JFC slopes. Three discoveries, uncertain completeness and coma-subtraction errors prevent distinguishing primordial from collisionally processed extrasolar planetesimals.

\section*{Acknowledgements}
We thank the referee, Ariel Graykowski, for comments that improved our treatment of the uncertainties in the nucleus extraction and the interstellar object size distribution.
This work uses observations made with the NASA/ESA/CSA \textit{James Webb Space Telescope}, obtained from the Mikulski Archive for Space Telescopes at the Space Telescope Science Institute. The observations belong to programmes 5094 and 4498. The authors used ChatGPT (OpenAI) for assistance with coding, editing, streamlining and organising the text, and take responsibility for the final content.

\section*{Data availability}
The calibrated MIRI/F1800W observations are available from the \href{https://mast.stsci.edu/portal/Mashup/Clients/Mast/Portal.html}{Mikulski Archive for Space Telescopes} under \textit{JWST} programmes 5094 (3I/ATLAS, observation 012) and 4498 (GSPC P330-E, observation 001).


\phantomsection
\label{main:lastpage}

\clearpage
\setcounter{page}{1}
\setcounter{section}{0}
\setcounter{subsection}{0}
\setcounter{subsubsection}{0}
\setcounter{figure}{0}
\setcounter{table}{0}
\setcounter{equation}{0}
\renewcommand{\thesection}{S\arabic{section}}
\renewcommand{\thesubsection}{\thesection.\arabic{subsection}}
\renewcommand{\thefigure}{S\arabic{figure}}
\renewcommand{\thetable}{S\arabic{table}}
\renewcommand{\theequation}{S\arabic{equation}}
\renewcommand{\thepage}{S\arabic{page}}
\def\theHsection{supp.\arabic{section}}
\def\theHsubsection{\theHsection.\arabic{subsection}}
\def\theHsubsubsection{\theHsubsection.\arabic{subsubsection}}
\def\theHfigure{supp.\arabic{figure}}
\def\theHtable{supp.\arabic{table}}
\def\theHequation{supp.\arabic{equation}}
\makeatletter
\gdef\@shorttitle{Supplement: 3I/ATLAS MIRI imaging}
\makeatother
\pagerange{stag2142, Supplementary material}
\twocolumn[{
\vspace*{24pt}
\raggedright\sloppy
{\huge\bfseries Supplementary material: \textit{JWST}/MIRI constraints on the nucleus of interstellar comet 3I/ATLAS and the interstellar object size distribution\par}
\vspace{16pt}
{\LARGE Bryce T. Bolin and Marco Delbo\par}
\vspace{22pt}
{\small 2026 November 4\par}
\vspace{22pt}
}]
\thispagestyle{titlepage}
\pdfbookmark[0]{Supplementary material}{supplementary-material}
\phantomsection
\label{supp:firstpage}

\section{Observing and calibration provenance}
\label{sec:provenance}
We analyse the MIRI/F1800W comet mosaic \texttt{jw05094-o012\_t003\_miri\_f1800w-sub128\_i2d.fits}, denoted $J$ before coma subtraction. The \texttt{DATE-OBS} keyword records 2025 December 22. Its eight constituent exposures each have an effective integration of 2.381 s, one integration and 20 groups in FASTR1 mode, as recorded in \texttt{HDRTAB}. Their summed integration is 19.048 s, consistent with the primary header. The observations span 08:02:20.426--08:23:48.950 UTC; we use the midpoint, 08:13:04.184 UTC, to calculate the thermal-model geometry. Table~\ref{tab:obs} gives the exposure metadata, pipeline versions and calibration reference contexts.

\begin{table*}
\centering
\caption{Input mosaics and calibration provenance. The calibrator exposure count is taken from its four constituent \texttt{HDRTAB} rows; its primary \texttt{NEXPOSUR}=28 does not describe those four F1800W entries. These products were not reprocessed to a common pipeline and reference context.}
\label{tab:obs}
\begin{tabular}{lll}
\toprule
Quantity & 3I/ATLAS & GSPC P330-E\\
\midrule
Programme / observation & 5094 / 012 & 4498 / 001\\
UTC date & 2025 December 22 & 2024 May 18\\
Filter / aperture & F1800W / SUB128 & F1800W / FULL\\
Constituent integration times & $8\times2.381$ s & $4\times55.501$ s\\
Summed effective integration & 19.048 s & 222.004 s\\
Pipeline version & 2.0.1 & 3.0.0\\
CRDS context & \texttt{jwst\_1535.pmap} & \texttt{jwst\_1584.pmap}\\
Comet mosaic dimensions & $157\times138$ pixels & ---\\
Comet pixel scale / solid angle & $0.1104032324$ arcsec pixel$^{-1}$ / $2.86492536\times10^{-13}$ sr & ---\\
\bottomrule
\end{tabular}
\end{table*}

We extract the empirical PSF of GSPC P330-E, a G-type spectrophotometric standard and G2V solar analogue, from \texttt{jw04498-o001\_t001\_miri\_f1800w\_i2d.fits}. The target coordinates identify the star near zero-based pixel $(760.70,591.86)$, away from the brightest pixel in the full mosaic. We subtract a robust plane fitted between 6 and 10 arcsec, with intercept 91.2448 MJy sr$^{-1}$, image-coordinate gradients 0.00246 and $-0.01883$ MJy sr$^{-1}$ pixel$^{-1}$, and local scatter 0.1915 MJy sr$^{-1}$. A cosine taper between 2.5 and 3.0 arcsec suppresses noisy wings and field contamination. We retain signed noise, which contributes approximately 8.1 per cent negative weight to the normalised empirical kernel; these negative values arise from noise in the PSF measurement.

We resample the stellar kernel to the comet pixel scale, retaining the aperture-axis alignment of both images without rotating by their difference in celestial roll. This resampling does not provide an exposure-by-exposure detector-to-mosaic PSF calculation. The stellar and comet products differ in pipeline and reference context, detector sampling and source spectral energy distribution. The quoted diameter errors exclude uncertainty from these PSF sampling and calibration differences.

\begin{figure}
\centering
\includegraphics[width=\columnwidth]{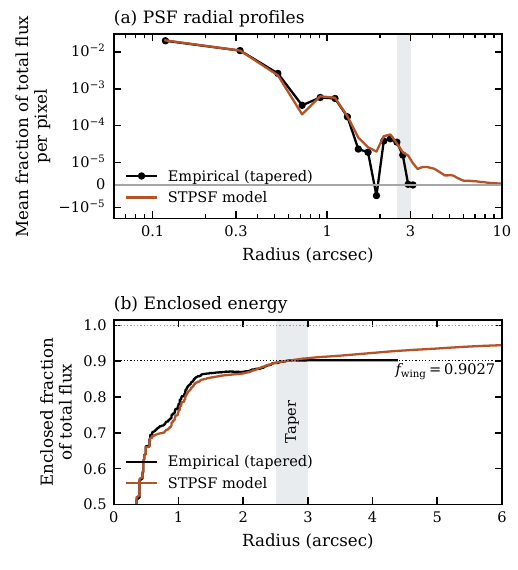}
\caption{Empirical and synthetic F1800W PSFs. (a) Azimuthal means of the empirical stellar kernel used for convolution and the STPSF model for a 5772-K blackbody, both normalised to total flux. The empirical curve retains signed noise, including a negative radial mean; the ordinate is logarithmic outside $\pm10^{-5}$ and linear near zero. (b) Corresponding enclosed-energy curves. The shaded interval is the 2.5--3-arcsec cosine taper applied to the empirical kernel. The STPSF-based retained fraction is $f_{\rm wing}=0.902689$, giving a scalar total-flux correction $1/f_{\rm wing}=1.107801$. The synthetic model's finite box contains 0.967655 of its total energy. Synthetic wings are used to estimate missing light, rather than being added to the empirical convolution image.}
\label{fig:psf_profile}
\end{figure}

We generate the synthetic comparison with the Space Telescope point-spread-function simulation package, STPSF 2.2.0 (formerly WebbPSF; \citealt{supp-Perrin2014}), its version 2.2.0 reference data and wavefront file \texttt{O2025122101-NRCA1\_FP6-1.fits}, at detector position $(67,935)$. The solar-spectrum calculation uses a 5772-K blackbody sampled at 15 wavelengths. Additional calculations at 200 and 300 K test spectral-colour effects; these temperatures are model inputs. Applying the empirical taper to the synthetic PSF gives a retained-light fraction $f_{\rm wing}=0.902689$ relative to its infinite normalisation. We use the finite empirical kernel throughout the image model and apply $1/f_{\rm wing}$ once to convert its fitted amplitude to an equivalent total flux. No synthetic core or wings are added to the empirical kernel. The measured stellar FWHM, $0.618765$ arcsec, sets the inner coma-fitting radius of $3.093825$ arcsec. Figure~\ref{fig:psf_profile} compares the empirical and synthetic profiles.

{The synthetic comparison quantifies the missing-wing correction: it increases the finite-template flux by 10.78 per cent and the diameter by 5.25 per cent at fixed thermal parameters. These values describe the applied correction, without an estimate of its uncertainty. The comparison does not calibrate the accuracy of the empirical core for the moving-target observations. The effects of spectral, sampling and calibration differences on the recovered nucleus flux remain uncalibrated, and the spread among the four extractions does not include them.}

\section{Coma model and photometric double checks}
\label{sec:coma_details}
We model the observed image $J$ using the unit-sum empirical PSF kernel $P$, the convolved coma $C=P*I_c$, and the point-source image $N=aP(x-x_n,y-y_n)$, with fitted normalisation $a$ and position $(x_n,y_n)$. Equations~(\ref{eq:coma})--(\ref{eq:turnover}) define the intrinsic coma. Model angles run from $+x$ towards $+y$ in the original image plane; the displayed images use the WCS to place north up and east to the left. The radial law has $A_4=689.95498$ MJy sr$^{-1}$ and $\gamma=0.78856695$, with coma centre $(77.922414,51.331854)$ in zero-based pixels and additional background fixed to zero.

Holding this radial law fixed, we fit the angular model in the outer annulus, $3.093825\leq\rho<6$ arcsec, using per-bin fractional-residual weights. We obtain $a_1=-0.037403$, $b_1=0.160915$, $a_2=-0.021174$, $b_2=-0.026036$ and turnover scale $t=1.805086$ arcsec, allowing $t$ to vary over 0.5--4 arcsec. The spatial scale $t$ sets the radius of maximum first-harmonic modulation and controls its inward extrapolation. The normalisation $g(\rho_0;t)=1$ defines $a_1$ and $b_1$ at 4 arcsec. We then fit the point-source position and amplitude inside 1 arcsec with $1/\mathrm{ERR}^2$ weights and allowed offsets of up to 1.5 native pixels. The fitted PSF centre is $(77.946176,51.067237)$, displaced by $(0.002623,-0.029215)$ arcsec from the coma centre.

Before convolution, we integrate the intrinsic cusp with ninefold spatial sampling, higher-order quadrature near the centre and an exact polar integral in the singular cell. Increasing the sampling to 13-fold changes the total PSF flux by $-0.00260$ mJy. The empirical PSF includes the detector response, so we apply no additional pixel box. The three comparison prescriptions retain the radial law and background while fixing the PSF centre, freeing its centre, or fitting a common coma/PSF centre (Table~\ref{tab:methods}). Main-text Fig.~\ref{fig:images}(e) and (f) compare the radial surface-brightness and outer-annulus azimuthal profiles. Figure~\ref{fig:extraction_supp} shows the intrinsic angular multiplier and direct PSF-subtraction check.

\citet[][Appendix~C and their Fig.~7]{supp-BelyakovMIRI2026} measure azimuthal profiles in 15$^\circ$ sectors of a 0.8--1.5-arcsec annulus and normalise each profile to its maximum. Their H$_2$O profile uses Observation~6 on 2025 December~16; the CO$_2$ and local dust-continuum profiles use Observation~15 on December~27. The dust continuum is measured near the approximately 15-$\mu$m CO$_2$ primary band. The related MRS mineralogical analysis finds a coma dominated by amorphous silicates \citep{supp-BelyakovSilicates2026}. All three profiles peak roughly anti-sunward, with greater angular contrast in the dust than in the gas. Their displayed dust curve spans approximately 0.6--1, compared with roughly 0.75--1 for our Fig.~\ref{fig:images}(f) after the same normalisation.

This graphical comparison suggests weaker modulation in our outer annulus, but the observations sample different radial and spectral components. Our December~22 profile measures absolute F1800W surface brightness in 20$^\circ$ sectors at 3.094--6 arcsec (approximately 4035--7824 km). Both data sets support a non-axisymmetric dust coma; their displayed ranges do not establish temporal evolution at a common aperture. Belyakov et al. measure position angle eastwards from north, while our fitted azimuth runs from image $+x$ towards $+y$. Comparing angular contrasts or peak directions quantitatively requires matched radial ranges, a common sky-angle convention and treatment of the different PSFs and observing epochs.

The green dashed profile in main-text Fig.~\ref{fig:images}(e) is the annular mean of $N=aP$, whose pixel values are in MJy sr$^{-1}$. For a unit-sum finite kernel, the equivalent total PSF flux is
\begin{equation}
 F_{\nu,\mathrm{PSF}}=\frac{10^9\Omega_{\rm pix}}{f_{\rm wing}}\sum_iN_i
 =\frac{10^9\Omega_{\rm pix}}{f_{\rm wing}}a,
\label{eq:psf_integral}
\end{equation}
where $\Omega_{\rm pix}$ is the pixel solid angle in sr and $10^9$ converts MJy to mJy. Pixels inside 1 arcsec constrain the amplitude, while the sum includes the full finite template. Equivalently, a radial integration weights the signed profile by annular area $2\pi\rho\,d\rho$, with angular coordinates in radians, and applies the same wing correction. The plotted profile omits non-positive model values on its logarithmic axes, so its displayed area cannot be used directly as a flux. Here $N$ denotes the point-source image; $N(>D)$ in Section~\ref{sec:supp_sfd} denotes population occupancy.

\subsection{Negative-masked aperture double check}
\label{sec:masked}
For coma-subtracted brightness $S_i=J_i-C_i$, let $w_i$ be the exact fractional area of pixel $i$ inside the 1-arcsec aperture about the reference coma centre, and let $m_i=1$ for valid pixels with $S_i>0$ and zero otherwise. For a shifted, unit-sum finite PSF $P_i$, we compute
\begin{align}
 F_+&=10^9\Omega_{\rm pix}\sum_i w_i m_i S_i,\\
 E_+&=f_{\rm wing}\sum_i w_i m_iP_i,\qquad F_{+,\rm corr}=F_+/E_+.
\label{eq:masked}
\end{align}
Here $\Omega_{\rm pix}$ is in sr, $S_i$ in MJy sr$^{-1}$ and $F_+$ in mJy, with STPSF retained-light fraction $f_{\rm wing}=0.902689$. Applying the same mask to the data sum and PSF fraction corrects for aperture losses and masked pixels. For Test~3, $F_+=7.51873$ mJy and $E_+=0.698089$ give $F_{+,\rm corr}=10.77044$ mJy. The PSF-fit total includes the scalar wing correction once, consistent with scaled-PSF nuclear photometry \citep{supp-Schambeau2015}. Because the aperture double check uses the same fitted coma and selects positive fluctuations, it does not provide an independent flux estimate.

\begin{figure*}
\centering
\includegraphics[width=0.96\textwidth]{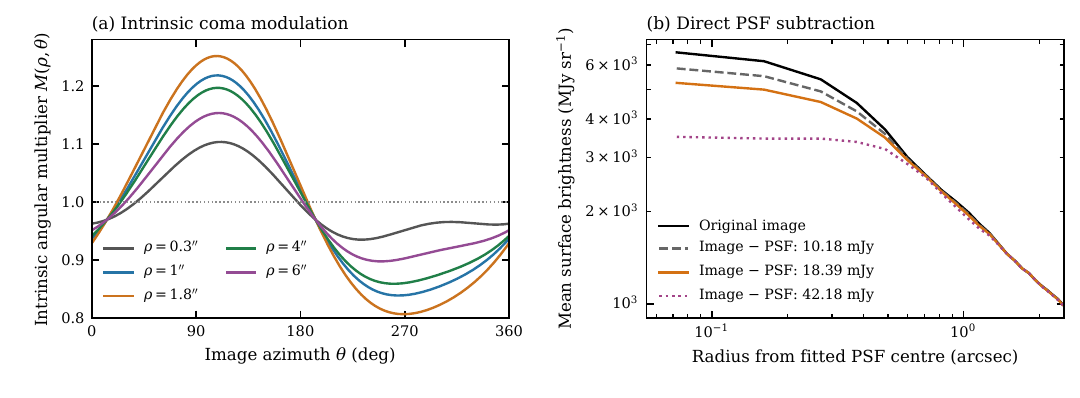}
\caption{Supplementary diagnostics for the Test~3 extraction. (a) Intrinsic angular multiplier at selected radii. (b) Direct subtraction of scaled PSFs from the observed MIRI/F1800W comet image $J$, before removing a coma model. The 10.18-mJy curve uses Test~3, 18.39 mJy is an additional trial amplitude, and 42.18 mJy marks the first central monotonicity failure across the first six one-pixel annuli. These trial amplitudes illustrate the direct-subtraction test and do not provide statistical flux limits. Radius in (b) is measured from the fitted PSF centre; the profiles use identical valid pixels. Radial and outer-annulus azimuthal comparisons appear in main-text Fig.~\ref{fig:images}(e) and (f).}
\label{fig:extraction_supp}
\end{figure*}

Following \citet{supp-Fernandez2013}, we also subtract a trial PSF directly from the observed image $J$ before removing the coma. The image remains centrally peaked at trial fluxes of zero and 10.176 mJy (Fig.~\ref{fig:extraction_supp}b). The radial profile first fails a monotonicity test over the innermost six one-pixel annuli near 42 mJy. This threshold depends on the annular binning and describes the residual profile shape; it is not a flux confidence limit.

\begingroup
\subsection{PSF-fitting radius and nucleus fraction}
\label{sec:radius_sensitivity}
The adopted 1-arcsec fitting radius covers the central PSF while limiting contamination from more distant coma residuals. It is 1.62 times the empirical PSF FWHM and encloses 77.83 per cent of the total, wing-corrected point-source model; it was not optimised against an independent nucleus measurement. To measure sensitivity to this choice, we repeat the original inverse-variance fit at radii of 0.8, 1.0 and 1.2 arcsec. We refit amplitude and position, retaining the centroid bounds, empirical kernel and wing correction, with each mask centred on the reference coma centre. The outer coma fit remains unchanged because its annulus is independent of the central fitting radius.

The repeated 1-arcsec fit reproduces the archived Test~3 flux of 10.176215 mJy. Reducing the radius to 0.8 arcsec increases the flux by 4.08 per cent, while increasing it to 1.2 arcsec reduces the flux by 4.99 per cent (Table~\ref{tab:radius_sensitivity}; Fig.~\ref{fig:uncertainty_tests}a). These shifts exceed the formal errors obtained with the coma held fixed and correspond to diameters of 2.14--2.24 km at $\eta=1$. This range describes sensitivity to fitting radius, without assigning a confidence level. Its lower end falls below the diameter allowance based on the four extraction prescriptions.

Within the same 257-pixel, 1-arcsec fitting mask, the fitted point source contributes 7.920 mJy out of the observed 229.228 mJy, or 3.46 per cent. We calculate both sums within the mask without a missing-wing correction, using the enclosed model flux rather than the total nucleus flux of 10.176 mJy. The coma therefore dominates the central signal, making the recovered nucleus flux sensitive to small errors in the extrapolated coma.

\begin{table}
\centering
\caption{{Test~3 fitting-radius sensitivity. The coma estimator and \mbox{PSF} normalisation are unchanged; amplitude and both PSF coordinates are refitted. Errors are the original fixed-coma, diagonal-ERR formal errors. Diameters use the same thermal conversion at $\eta=1$.}}
\label{tab:radius_sensitivity}
\begin{tabular}{rrrr}
\toprule
Radius (arcsec) & $F_\nu$ (mJy) & Change (\%) & $D$ (km)\\
\midrule
0.8 & $10.592\pm0.019$ & $+4.08$ & 2.243\\
1.0 & $10.176\pm0.019$ & 0.00 & 2.199\\
1.2 & $9.669\pm0.018$ & $-4.99$ & 2.143\\
\bottomrule
\end{tabular}
\end{table}

\subsection{Propagation of coma-parameter uncertainty}
\label{sec:coma_parameter_covariance}
We extract the point source in three stages. First, we fit the radial normalisation and slope to 27 arithmetic radial means, weighting the bins equally in logarithmic brightness. We then fit the four angular coefficients and turnover scale in the outer annulus with the radial law fixed, followed by the PSF amplitude and position in the core. The original formal PSF error described only this final fit and excluded uncertainty propagated from the preceding coma fits.

To propagate the coma uncertainty, we differentiate all three estimators. The calculation retains correlations from shared outer pixels, the dependence of angular-fit weights on the radial model, and the residual-dependent curvature of the fitting objective. Let $\boldsymbol j$ denote the image pixels and $\boldsymbol\beta=(\ln[A_4/A_{\rm ref}],\gamma,a_1,b_1,a_2,b_2,t)$ the coma parameters, with $A_{\rm ref}=1$ MJy sr$^{-1}$. The derivatives $G_{ki}=\partial\beta_k/\partial j_i$ and $\ell_i=\partial F_\nu/\partial j_i$ give the linear propagation
\begin{equation}
\begin{split}
\boldsymbol\Sigma_\beta&=\mathbf G\boldsymbol\Sigma_j\mathbf G^{\mathsf T},\\
\sigma_F^2&=\boldsymbol\ell^{\mathsf T}\boldsymbol\Sigma_j\boldsymbol\ell,
\end{split}
\label{eq:sequential_covariance}
\end{equation}
where $\boldsymbol\Sigma_j$ is the image-noise covariance. The vector $\boldsymbol\ell$ includes the flux response to both the core pixels and the extrapolated coma. We check the derivatives by repeating the full nonlinear fit for positive and negative perturbations in two independent image-noise directions. The flux responses agree with the linear derivatives to better than $2.4\times10^{-6}$ in relative value. This agreement checks the local propagation but does not establish confidence-interval coverage.

Using $\boldsymbol\Sigma_j=\operatorname{diag}(\mathrm{ERR}_i^2)$, we obtain $\gamma=0.78857\pm0.00028$ and $A_4=689.955\pm0.037$ MJy sr$^{-1}$, with correlation coefficient 0.374. Propagating all seven coma parameters contributes 0.1013 mJy to the flux uncertainty; combining this with the 0.0185-mJy core contribution gives $\sigma_F=0.1030$ mJy. At fixed thermal normalisation, $D\propto F_\nu^{1/2}$ gives $\sigma_D=D\sigma_F/(2F_\nu)=0.0111$ km. These errors assume the adopted PSF, zero background, fixed coma centre and coma functional form. They exclude uncertainties in untested inner-coma profiles, calibration and beaming.

\subsection{Correlations between mosaic pixels}
\label{sec:pixel_covariance}
Resampling can correlate neighbouring pixels \citep{supp-FruchterDrizzle2002}. The original formal PSF error and the bars in main-text Fig.~\ref{fig:images} use the pipeline ERR array without inter-pixel covariance. With the coma fixed, the original Gauss--Newton approximation gives an error of 0.018541 mJy, compared with 0.018536 mJy from the full local curvature of the objective. Both estimates assume independent image pixels.

We test the effect of pixel correlations while retaining the fitted estimator and marginal ERR variances. We form normalised residuals $r_i=(J_i-C_i-N_i)/\mathrm{ERR}_i$, subtract their mean in the outer fitting mask $M$, and set $z_i=M_i(r_i-\overline r_M)$, with zero values outside the mask. We then define
\begin{equation}
\begin{split}
R(\boldsymbol h)&=\frac{\sum_i z_i z_{i+\boldsymbol h}}{\sum_i z_i^2},\\
R_L(\boldsymbol h)&=R(\boldsymbol h)
 \left[1-\frac{|h_x|}{L}\right]_+
 \left[1-\frac{|h_y|}{L}\right]_+,\\
(\Sigma_j)_{ij}&=\mathrm{ERR}_i\mathrm{ERR}_j
 R_L(\boldsymbol x_j-\boldsymbol x_i),
\end{split}
\label{eq:pixel_covariance_test}
\end{equation}
where $[u]_+=\max(u,0)$ and $L$ is a chosen taper extent in mosaic pixels. With its fixed denominator and zero padding, $R$ is the autocorrelation of a finite field. Multiplication by the separable triangular taper preserves positive semidefiniteness, while unit zero-lag correlation preserves each ERR variance. Setting $L=1$ recovers independent pixels. The chosen values of $L$ test sensitivity to correlations; they are not measured instrumental correlation lengths.

Propagating each covariance through equation~(\ref{eq:sequential_covariance}), including covariance between the core and outer annulus, gives $\sigma_F=0.181$--0.803 mJy for $L=2$--17 pixels (Table~\ref{tab:pixel_covariance}; Fig.~\ref{fig:uncertainty_tests}b). This compares with 0.103 mJy for independent pixels and contributes 0.020--0.087 km to the diameter uncertainty at fixed thermal normalisation. The fixed-coma column uses the original Gauss--Newton response. The sequential column includes the full local curvature and correlations among all coma parameters.

These calculations assume that the residual correlation shape is spatially stationary and can be transferred from the outer annulus to the core. The normalised annulus residuals have standard deviation 5.89, exceeding unity, and the central fit has $\chi^2/\nu=380.9$ for 254 nominal degrees of freedom. The mosaics alone cannot separate residual coma structure and PSF mismatch from instrumental noise. The residual correlations therefore do not measure drizzle covariance, and rescaling errors by $\sqrt{\chi^2/\nu}$ would not establish a total uncertainty. Our sensitivity calculations retain the ERR variances and exclude the excess residual amplitude. Calibrating a total error requires individual-exposure data or independent measurements of the noise.

\begin{table}
\centering
\caption{{Pixel-correlation sensitivity at the adopted 1-arcsec fitting radius. $L$ is a chosen taper extent, with one pixel equal to 0.110403 arcsec. Flux errors are in mJy; the diameter column is the sequential contribution in km at fixed thermal normalisation. No row is a calibrated total uncertainty.}}
\label{tab:pixel_covariance}
\begin{tabular}{rrrr}
\toprule
$L$ (pixels) & $\sigma_F$, fixed coma & $\sigma_F$, sequential & $\sigma_D$\\
\midrule
1 & 0.0185 & 0.1030 & 0.0111\\
2 & 0.0346 & 0.1810 & 0.0196\\
3 & 0.0489 & 0.2539 & 0.0274\\
5 & 0.0714 & 0.3834 & 0.0414\\
9 & 0.0973 & 0.5823 & 0.0629\\
17 & 0.1168 & 0.8027 & 0.0867\\
\bottomrule
\end{tabular}
\end{table}

\begin{figure*}
\centering
\includegraphics[width=\textwidth]{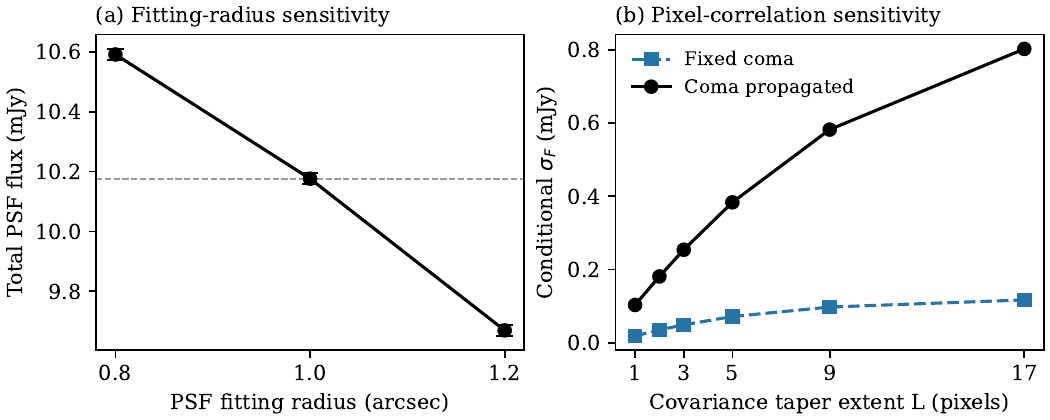}
\caption{{Additional extraction tests. (a) Total PSF flux versus fitting radius, with the original fixed-coma, diagonal-ERR formal errors; both centroid coordinates are refitted. The horizontal line marks the adopted 1-arcsec result. (b) Conditional flux uncertainty versus the chosen covariance taper extent, retaining pipeline ERR variances. Blue squares hold the coma fixed; black circles propagate the complete sequential coma-plus-PSF estimator. The curves test assumed correlations and do not represent a measured total error.}}
\label{fig:uncertainty_tests}
\end{figure*}

\subsection{Uniform-background sensitivity}
\label{sec:background_sensitivity}
We fix the additional background to zero because an independent off-coma sky measurement is unavailable. A residual positive constant flattens the logarithmic radial profile and changes its fitted slope and normalisation. Removing that constant would change both the extrapolated coma and the central data, so its effect on the recovered nucleus flux must be propagated through the full estimator.

We test this response by adding uniform offsets $B=-1$ and $+1$ MJy sr$^{-1}$ to $J$ and repeating the radial, angular and free-position PSF fits. The recovered fluxes are 9.9089 and 10.4419 mJy, respectively, compared with the unperturbed 10.1762 mJy. The finite-difference response, $dF_\nu/dB=0.26649$ mJy per (MJy sr$^{-1}$), agrees with the full sequential derivative to $9.2\times10^{-6}$ in relative value. The offsets of $\pm1$ MJy sr$^{-1}$ are chosen perturbations, without a measured background uncertainty or prior. In the absence of an off-coma sky constraint, the reported measurement errors include no background variance.
\endgroup

\section{Thermal conversion and diameter uncertainty}
\label{sec:thermal_details}
\subsection{NEATM implementation}
We use a monochromatic NEATM implementation with $p_V=0.05$, $\eta=1$, $\epsilon=0.9$, $G=0.15$ and observing geometry $r_h=2.37725$ au, $\Delta=1.79812$ au and phase angle $\alpha=22.55^\circ$. For $S_\odot=1361.6$ W m$^{-2}$ and $\sigma=5.6704\times10^{-8}$ W m$^{-2}$ K$^{-4}$, equation~(\ref{eq:temperature}) gives $T_{\rm SS}=260.8305$ K. The monochromatic model integrates the temperature-dependent Planck radiance over the visible, illuminated surface \citep{supp-DelboThermal2002}. For radius $R_n=D/2$,
\begin{equation}
 F_\nu=\frac{\epsilon R_n^2}{\Delta^2}\int_{\mu_0>0,\,\mu_o>0} B_\nu(T_{\rm SS}\mu_0^{1/4})\mu_o\,d\Omega.
\end{equation}
Here $\mu_0=\cos i$ and $\mu_o=\cos e_o$, where $i$ and $e_o$ are the angles between the outward surface normal and the directions towards the Sun and observer. The integration includes surface elements that are both illuminated ($\mu_0>0$) and visible ($\mu_o>0$). The Planck radiance $B_\nu$ is weighted by projected area through $\mu_o$; $d\Omega$ is a solid-angle element on the unit sphere, corresponding to physical area $dS=R_n^2d\Omega$. We express radius and distance in consistent units and use the dayside temperature distribution and zero night-side emission of \citet{supp-Harris1998}. At fixed thermal parameters and geometry, the integral is independent of size and $F_\nu\propto R_n^2\propto D^2$. The full surface, illuminated hemisphere and projected disc have areas $\pi D^2$, $\pi D^2/2$ and $\pi D^2/4$, respectively; calculating the flux at non-zero phase angle still requires the temperature- and projection-weighted integral. We evaluate it on a grid with solar-zenith and azimuthal steps $\pi/(2N)$ and $2\pi/N$, using $N=500$ sampling intervals and visible elements with $T\geq4$ K. In this calculation, $N$ specifies the integration grid.

At 17.875 $\mu$m the 1-km model gives $U_1=2.10420014$ mJy, and
\begin{equation}
 D=\sqrt{F_{\nu,\mathrm{PSF}}/U_1}\,\mathrm{km}.
\label{eq:marco_scale}
\end{equation}
Applying this conversion to the PSF-fit fluxes gives the four diameters in Table~\ref{tab:methods}. The calculation is monochromatic, without integration over the filter response or a source-specific colour correction. MIRI documentation gives a pivot wavelength of 17.984 $\mu$m and tabulates colour corrections \citep{supp-MIRIColour2026}. The diameter errors below exclude uncertainty in a source-specific colour correction.

\subsection{Extraction spread, beaming parameter and albedo}
The diameter errors in Table~\ref{tab:methods} are calculated as
\begin{equation}
 \sigma_{D,0}=\frac{D}{2}\left[\left(\frac{\sigma_F}{F_{\nu,\mathrm{PSF}}}\right)^2+\left(\frac{0.05\,\mathrm{mJy}}{U_1}\right)^2\right]^{1/2}.
\end{equation}
{The second term is an assumed allowance inherited from the supplied 1-km NEATM calculation. Its value was not derived from calibration observations or parameter-sensitivity tests, and the calculation specifies neither a probability distribution nor a decomposition into physical sources of uncertainty. It contributes 2.38 per cent in $U_1$ and 1.19 per cent in diameter. We retain this term to document the error convention in Table~\ref{tab:methods}; it is not a measured MIRI calibration error and does not include beaming, colour correction, PSF mismatch or coma subtraction.} This term dominates the formal PSF errors of approximately 0.0185 mJy, giving diameter errors of 0.026--0.027 km. {To update the Test~3 allowance, we substitute the propagated $\sigma_F=0.1030$ mJy from Section~\ref{sec:coma_parameter_covariance}, obtaining $\sigma_{D,0}=0.0284$ km, and include the extraction spread about 2.199 km:}
\begin{equation}
\begin{aligned}
 \sigma_{D,-}&=\sqrt{0.0284^2+0.027^2}\ \mathrm{km},\\
 \sigma_{D,+}&=\sqrt{0.0284^2+0.044^2}\ \mathrm{km}.
\end{aligned}
\end{equation}
{The resulting allowances, 0.0392 and 0.0524 km, retain the rounded value $D=2.20^{+0.05}_{-0.04}$ km. They exclude the additional fitting-radius and pixel-correlation sensitivities in Sections~\ref{sec:radius_sensitivity}--\ref{sec:pixel_covariance}.} This allowance describes the spread among four correlated prescriptions; it is neither a standard error on their mean nor a calibrated total confidence interval. Untested inner-coma profiles, PSF calibration and background subtraction contribute further uncertainties.

For each assumed $\eta$, we recompute the unit-diameter flux $U(\eta)$ and obtain $D(\eta)=\sqrt{F_{\nu,\mathrm{PSF}}/U(\eta)}\,\mathrm{km}$. Over $0.6\leq\eta\leq2.2$, the Test~3 diameter spans 1.78--3.20 km, expanding to 1.76--3.27 km across all four extractions. These ranges describe sensitivity to the adopted beaming parameter. The single-band measurement does not determine a probability distribution for $\eta$, so the ranges cannot be interpreted as thermal confidence intervals \citep{supp-Harris1998,supp-Delbo2015}.

Using the optical relation \citep{supp-Harris1998}
\begin{equation}
 p_V=\left(\frac{1329\,\mathrm{km}}{D}\right)^2 10^{-0.4H_V},
\end{equation}
with $H_V=17.1\pm0.4$ \citep{supp-Hui2026} gives $p_V=0.0528$. First-order propagation of the optical-magnitude and expanded diameter errors gives approximately $p_V=0.053\pm0.020$. We hold $\eta=1$ and retain $p_V=0.05$ in the thermal model when deriving the optical albedo; the propagated error excludes rotational variability and phase differences between epochs.

\section{Residence-time estimate of the ISO size distribution}
\label{sec:supp_sfd}
\begin{table}
\centering
\small
\caption{Joint SFD sensitivity. {Each row changes the indicated diameter, residence time or discovery conversion, holding other inputs fixed.} Uniform distributions are assumed priors used to test sensitivity to diameter and beaming parameter.}
\label{tab:sfd_sensitivity}
\begin{tabular}{lrr}
\toprule
Case & Median $q$ & 68.27 per cent interval\\
\midrule
Fiducial $D_3=2.2$ km & 2.868 & 1.845--3.795\\
Test 1: $D_3=2.243$ km & 2.841 & 1.818--3.773\\
Test 2: $D_3=2.172$ km & 2.885 & 1.863--3.810\\
Uniform $D_3=2.172$--2.243 km & 2.863 & 1.841--3.792\\
$\eta=0.6$: $D_3=1.779$ km & 3.157 & 2.149--4.044\\
$\eta=2.2$: $D_3=3.205$ km & 2.355 & 1.365--3.354\\
Uniform $\eta=0.6$--2.2 & 2.771 & 1.719--3.736\\
Uniform $\eta$ + four models & 2.768 & 1.716--3.734\\
$T_3=15$ yr, $c_3=1$ & 2.765 & 1.691--3.733\\
$T_3=21$ yr, $c_3=0.1$ & 2.353 & 1.068--3.503\\
Horizons residence time & 2.867 & 1.845--3.795\\
{$D_2=0.4$ km} & {1.545} & {0.717--2.736}\\
{$D_2=1.0$ km} & {2.860} & {2.003--3.608}\\
\bottomrule
\end{tabular}
\end{table}

\begin{table*}
\centering
\small
\caption{Comet SFD comparisons. The values from Boe et al. are asymptotic cumulative equivalents, not a cumulative fit through the transition.}
\label{tab:comet_sfd_comparison}
\begin{tabular}{llll}
\toprule
Study & Population & Diameter regime (km) & Cumulative exponent $q$\\
\midrule
This work & ISO fiducials & 0.2--2.2 & $2.87^{+0.93}_{-1.02}$ (68.27 per cent)\\
\citet{supp-Fernandez2013} & JFCs, observed & 2.8--18 tested bounds & 1.92; 0.23 fit-range dispersion\\
\citet{supp-Bauer2017} & JFCs, debiased & 0.75--25 bin centres & $2.3\pm0.2$\\
\citet{supp-Bauer2017} & LPCs, debiased & 0.75--25 bin centres & $1.0\pm0.1$\\
\citet{supp-Boe2019} & LPCs, small branch & $\sim0.1$--2.1 & $0.35\pm0.15$ (stat) $\pm0.45$ (sys)\\
\citet{supp-Boe2019} & LPCs, large branch & $\gtrsim3.7$ & $3.60\pm0.45$ (stat) $\pm0.75$ (sys)\\
\bottomrule
\end{tabular}
\end{table*}

\subsection{Historical normalisation and adopted sizes}
\label{sec:historical}
We estimate the mean number of ISOs larger than $D$ present within 3 au, $N(>D)$. For a steady population, this occupancy is the arrival rate multiplied by the mean residence time; it differs from both a discovery count and a number density in au$^{-3}$. We denote estimates from individual discoveries by $\widehat N_i$ and use $N(>D)$ for the fitted cumulative population. Following \citet{supp-Bolin2020}, we associate each estimate with the adopted diameter of that object, assuming that its discovery-to-abundance conversion represents the population above that threshold.

Using the \citet{supp-Meech2017} abundance of approximately one 1I-like object inside 1 au, \citet{supp-Bolin2020} obtained $\widehat N_1=13$ inside 3 au with their gravitational-focusing prescription. This conversion includes focusing as well as the volume ratio $3^3$. Their 2I estimate, $\widehat N_2=0.04$, is the rounded fraction of a 15-yr search interval spent within 3 au. We retain these abundances and update the associated diameter thresholds to 0.2 and 0.8 km. Using their original diameters of 0.25 and 1.4 km gives a two-point slope of 3.36, close to their reported value of 3.38.

For 3I, we assume unit completeness over a 21-yr calendar baseline, giving an arrival rate $\widehat\Gamma_3=1/(21\,\mathrm{yr})=0.04762$ yr$^{-1}$. Multiplying by $\tau_3=0.4060237$ yr gives $\widehat N_3=0.0193345$. Setting $c_3=1$ assumes complete coverage throughout the interval. Changes in sky coverage, limiting magnitude and activity-dependent detection efficiency make the effective interval $c_3T_3$ uncertain \citep{supp-Jedicke2016}. We exclude this uncertainty from the Poisson counting interval and test alternative $c_3T_3$ values in Section~\ref{sec:sensitivity}. Table~\ref{tab:sfd_inputs} lists the diameters, occupancies and conversion factors. The 21-yr baseline applies only to 3I; the 1I and 2I occupancies remain 13 and 0.04.

\begin{table}
\centering
\small
\caption{Inputs to the approximate joint SFD fit. Each discovery has $k_i=1$. The estimated mean occupancies $\widehat N_i$ and conversions $E_i=k_i/\widehat N_i$ are dimensionless; the latter are fixed calibration factors, not independently measured survey exposures.}
\label{tab:sfd_inputs}
\begin{tabular}{lrrr}
\toprule
Object & $D_i$ (km) & $\widehat N_i$ & $E_i$\\
\midrule
1I & 0.2 & 13 & 0.076923\\
2I & 0.8 & 0.04 & 25\\
3I & 2.2 & 0.0193345 & 51.7211\\
\bottomrule
\end{tabular}
\end{table}

\citet{supp-Bolin2018} derived an effective radius of 0.130 km for 1I at $p_V=0.03$, noting that observations near lightcurve maximum likely overestimated its representative size. Rescaling $D=0.260$ km by $\sqrt{0.03/0.05}$ gives 0.201 km, which we round to the fiducial diameter of 0.2 km. The $3\sigma$ \textit{Spitzer} limit of $0.3\,\mu$Jy at 4.5 $\mu$m gives beaming-dependent diameter limits of 98 and 140 m for $\eta=0.8$ and 1.1 \citep{supp-Trilling2018}. Their $\eta=2.5$ model permits our fiducial diameter, with a quoted limit of 440 m that imposes an albedo floor of 0.01. For 2I, we use the nominal radius of 0.4 km (diameter 0.8 km) derived by \citet{supp-Jewitt2020} for a unit active fraction of the Sun-facing hemisphere. Their profile and acceleration constraints bracket radii of approximately 0.2--0.5 km; \citet{supp-Bolin2020} independently report an upper radius limit of 0.7 km. {We use 0.8 km in the reference fit and test diameters of 0.4--1.0 km in Section~\ref{sec:sensitivity}, without assigning a measured diameter prior.}

\subsection{Joint Poisson inference}
\label{sec:joint_sfd}
We describe the cumulative population by $N(>D)=N_0[D/(1\,\mathrm{km})]^{-q}$, where $q$ is the negative logarithmic slope of abundance against diameter. Each abundance estimate comes from one discovery, so we use a discrete counting likelihood, as commonly applied in X-ray astronomy \citep{supp-Cash1979,supp-Park2006}. With $x_i=\ln[D_i/(1\,\mathrm{km})]$ and the conversion factors $E_i=1/\widehat N_i$ held fixed (Table~\ref{tab:sfd_inputs}), the population model predicts $\mu_i=E_iN_0e^{-qx_i}$ discoveries. This calibration maps the individual estimate $N(>D_i)=\widehat N_i$ to an expected count $\mu_i=1$, equal to the observed count $k_i=1$.

Assuming the three one-discovery likelihood terms are independent, the likelihood is
\begin{equation}
 \mathcal L(N_0,q)=\prod_{i=1}^3\frac{\mu_i^{k_i}e^{-\mu_i}}{k_i!}.
\label{eq:poisson_likelihood}
\end{equation}
Each term represents one discovery with its fixed conversion factor $E_i=1/\widehat N_i$. The diameter thresholds are nested: every object larger than 2.2 km also exceeds 0.8 and 0.2 km. The likelihood therefore does not describe disjoint size-bin counts or cumulative catalogue counts $(3,2,1)$. Its credible interval propagates Poisson counting noise at fixed $D_i$ and $E_i$, excluding survey-completeness uncertainty and correlations between the cumulative abundance estimates.

{We use this factorisation as an exploratory counting approximation. Although the three objects were discovered separately, their abundance errors need not be independent: the size thresholds are nested, and survey histories and selection assumptions overlap. A shared multiplicative calibration error can primarily shift $N_0$, while size-dependent selection errors can alter $q$. A joint survey-selection model is needed to determine how these correlations change the credible interval. The quoted interval therefore quantifies uncertainty within the adopted counting model; it is not a calibrated uncertainty on the intrinsic ISO population.}

Defining $K=\sum_i k_i=3$ and $S(q)=\sum_iE_i e^{-qx_i}$, we collect the likelihood terms as
\begin{equation}
 \mathcal L(N_0,q)\propto N_0^K e^{-N_0S(q)}e^{-q\sum_i k_ix_i},
\end{equation}
where we omit factors independent of $N_0$ and $q$. We assume a log-uniform prior on $N_0>0$ and a uniform prior on $q\geq0$, giving $p(N_0,q)\propto1/N_0$. We integrate over the unknown normalisation using the gamma-function identity
\begin{equation}
 \int_0^\infty N_0^{K-1}e^{-N_0S(q)}\,dN_0
 =\frac{\Gamma(K)}{S(q)^K}.
\end{equation}
Thus
\begin{equation}
 p(q\mid\boldsymbol{k})\propto\frac{e^{-q\sum_i k_ix_i}}{S(q)^K},\qquad
 N_0\mid q,\boldsymbol{k}\sim\operatorname{Gamma}[K,S(q)],
\label{eq:jointposterior}
\end{equation}
where Gamma uses the shape--rate convention. This Poisson--gamma calculation \citep{supp-Park2006}, with the stated prior and adopted inputs, gives
\begin{equation}
\begin{aligned}
 p(q\mid\boldsymbol{k})&\propto\frac{(0.2\times0.8\times2.2)^{-q}}{[S(q)]^3},\\
 S(q)&=0.076923(0.2)^{-q}+25(0.8)^{-q}\\
 &\quad+51.7211(2.2)^{-q}.
\end{aligned}
\label{eq:numeric_q}
\end{equation}
The numerical diameter factors are expressed in units of 1 km. We normalise this density over $q\geq0$ and integrate its cumulative probability, obtaining the 15.8655th, 50th and 84.1345th percentiles at 1.8451, 2.8676 and 3.7954. The posterior median and central 68.27 per cent interval are therefore $q=2.87^{+0.93}_{-1.02}$, with a central 95 per cent interval of 0.855--4.629. Figure~\ref{fig:sfd} instead plots the maximum-likelihood curve, $q_{\rm ML}=2.977$ and $N_{0,\rm ML}=0.04778$. Its pointwise band describes uncertainty in mean abundance, obtained by integrating the conditional gamma distribution over $q$ and retaining slope--normalisation covariance. Related integration over nuisance parameters is used in particle-physics counting experiments \citep{supp-Cousins1992}, although their hybrid upper-limit construction differs from these Bayesian credible intervals.

\subsection{Descriptive fit and counting intervals}
For comparison, an ordinary least-squares fit in $y_i=\ln\widehat N_i$ gives \citep{supp-Hogg2010}
\begin{equation}
 q_{\rm LS}=-\frac{\sum_i(x_i-\bar x)(y_i-\bar y)}{\sum_i(x_i-\bar x)^2}=2.8023.
\end{equation}
We propagate counting uncertainty through this descriptive estimator using independent Jeffreys priors $p(\lambda_i)\propto\lambda_i^{-1/2}$ for the expected counts \citep{supp-Jeffreys1946}. One discovery gives $\lambda_i\mid k_i=1\sim\operatorname{Gamma}(3/2,1)$. Propagating $N_i^*=\widehat N_i\lambda_i$ through the least-squares fit gives a 68.27 per cent interval of 2.266--3.339 for $q_{\rm LS}$. The reported $q=2.87^{+0.93}_{-1.02}$ and its interval come from the joint Poisson posterior.

For the displayed counting bars we use the exact Poisson confidence construction of \citet{supp-Garwood1936}, widely used in astronomy \citep{supp-Gehrels1986}:
\begin{equation}
 \lambda_L=\tfrac12\chi^2_{2k}(p),\qquad
 \lambda_U=\tfrac12\chi^2_{2(k+1)}(1-p),
\end{equation}
where $p=(1-0.68268949)/2$ and $\chi^2_\nu(p)$ is the chi-square quantile. For $k=1$, $[\lambda_L,\lambda_U]=[0.172754,3.299527]$; multiplying by $\widehat N_i$ gives the occupancy bars. These are confidence intervals for separate counts, distinct from the joint Bayesian slope interval.

\subsection{Residence time within 3 au}
\label{sec:residence}
For a two-body hyperbola \citep{supp-Fitzpatrick2012}, let $\mu_\odot=GM_\odot$ be the solar gravitational parameter, $v_\infty$ the asymptotic speed and $r_p$ the perihelion distance. Define the positive semimajor-axis magnitude $A_h=\mu_\odot/v_\infty^2=|a_{\rm orb}|$ and $e=1+r_p/A_h$, where $a_{\rm orb}<0$ for the hyperbolic orbit and $e$ is the eccentricity. At hyperbolic anomaly $H$, the heliocentric radius is $r=A_h(e\cosh H-1)$. The boundary anomaly and residence time within a sphere of radius $R$ are
\begin{equation}
\begin{aligned}
 H_R&=\operatorname{arcosh}\!\left(\frac{1+R/A_h}{e}\right),\\
 \tau(R)&=2\sqrt{\frac{A_h^3}{\mu_\odot}}(e\sinh H_R-H_R).
\end{aligned}
\label{eq:residence}
\end{equation}
The factor two includes inbound and outbound motion. Here $\mu_\odot$ is a gravitational parameter, whereas $\mu_i$ above denotes expected discovery counts. To calculate the residence time inside 3 au, insert $R=3$ au in the expression for $H_R$, then insert that anomaly into $\tau(R)$. With $\mu_\odot=1.3271244004\times10^{11}$ km$^3$ s$^{-2}$, $v_\infty=58$ km s$^{-1}=12.2351$ au yr$^{-1}$ and $r_p=1.356$ au, $A_h\simeq0.2637$ au, $e\simeq6.142$, $H_{3\rm au}\simeq1.3256$ and $\tau_3=0.4060$ yr (148.30 d).

We compare the two-body estimate with geometric heliocentric vectors from JPL Horizons \citep{supp-Giorgini1996}, solving $|\boldsymbol r(t)|=3$ au on the inbound and outbound legs. Solution JPL\#54, dated 2026 February 19, gives crossings on 2025 August 16 at 07:28:22 TDB and 2026 January 11 at 15:39:15 TDB. The resulting residence time, 148.3409 d ($0.406135$ yr), exceeds the two-body value by 0.0275 per cent. Horizons includes planetary perturbations and the solution's fitted non-gravitational acceleration, while our two-body estimate uses rounded orbital parameters. This comparison tests the residence-time approximation against an ephemeris, without an independent orbit fit. With a 21-yr baseline and unit completeness, the Horizons residence time gives $\widehat N_3=0.0193398$ and preserves the slope median $q=2.87$ to two decimal places (Table~\ref{tab:sfd_sensitivity}).

The occupancy estimator $\widehat N=k\tau/(cT)$ multiplies arrival rate by residence time, following \citet{supp-Bolin2020}, and is equivalent to Little's law in queueing theory \citep{supp-Little1961}. Residence time describes passage through the adopted volume; elongation, sky coverage, limiting magnitude and activity determine discovery completeness \citep{supp-Jedicke2016}. We treat the observed trajectory as representative and retain the 1I focusing conversion of \citet{supp-Bolin2020} from the abundance of \citet{supp-Meech2017}.

\subsection{Diameter and exposure sensitivity}
\label{sec:sensitivity}
We repeat the joint calculation for the four extraction diameters, the full $D(\eta)$ curve and alternative values of $c_3T_3$ (Table~\ref{tab:sfd_sensitivity}). The nominal fit uses the rounded diameter $D_3=2.2$ km; using 2.199 km preserves the median $q=2.87$ to two decimal places. For the illustrative uniform-$\eta$ prior, we integrate the joint likelihood over $0.6\leq\eta\leq2.2$ before normalisation. This integrates the assumed beaming distribution without averaging separately normalised slope posteriors. We also test a uniform diameter prior over 2.172--2.243 km. These priors describe chosen sensitivity tests and are not measured from the data. Varying the beaming parameter gives slope medians of 2.35--3.16, compared with 2.84--2.89 across the four extraction diameters, with survey completeness held fixed throughout.

{Changing only the adopted 2I diameter to $D_2=0.4$ or 1.0 km gives $q=1.55^{+1.19}_{-0.83}$ or $2.86^{+0.75}_{-0.86}$, respectively, compared with $2.87^{+0.93}_{-1.02}$ at 0.8 km (Table~\ref{tab:sfd_sensitivity}). The dependence is non-monotonic, with a median of 2.879 at $D_2=0.9$ km. Adopting the lower 2I diameter substantially reduces the inferred slope. These tests hold the abundance conversions fixed, without recalculating size-dependent discovery selection. The 1I diameter also depends on albedo, shape and rotational sampling; we have not marginalised over its uncertainty.}

\subsection{Comparison with Solar System comet populations}
\label{sec:comet_sfd_comparison}
We compare populations using the positive cumulative exponent $q$ (Table~\ref{tab:comet_sfd_comparison}), which is unchanged when converting radius to diameter. \citet{supp-Fernandez2013} combine 89 SEPPCoN nuclei with nine objects from the literature. Their slope dispersion of 0.23 describes variation across 20 choices of fitting limits, rather than a propagated measurement error. \citet{supp-Bauer2017} debias both JFC and LPC samples, obtaining slopes of $2.3\pm0.2$ and $1.0\pm0.1$, respectively. Table~\ref{tab:comet_sfd_comparison} gives the diameter ranges for comparison with our 0.2--2.2-km ISO range.

\citet{supp-Boe2019} express the distribution as $dN/dH_N\propto10^{\alpha H_N}$. At fixed albedo, $H_N=C-5\log_{10}D$ gives $dN/dD\propto D^{-(5\alpha+1)}$ and an asymptotic cumulative exponent $q=5\alpha$. Their small- and large-nucleus branches join smoothly near 2.8 km for albedo 0.04. The large-nucleus branch lies mostly above our ISO diameter range, while the small-nucleus branch is shallower. Comparisons remain sensitive to selection: our ISO estimates use individual discoveries without survey debiasing, whereas \citet{supp-Bauer2017} and \citet{supp-Boe2019} correct their comet distributions for survey selection.


\phantomsection
\label{supp:lastpage}
\end{document}